\documentclass[10pt,conference]{IEEEtran}

\usepackage[T1]{fontenc}
\usepackage{cite}
\usepackage{amsmath}
\usepackage{graphicx}
\usepackage{booktabs}
\usepackage{url}
\usepackage{xcolor}
\usepackage{listings}
\usepackage{balance}

\newcommand{\answer}[2]{\vspace{2pt}\noindent\textbf{Answer to #1.} #2\vspace{2pt}}
\newcommand{\rqline}[2]{\noindent\emph{#1: #2}\par\vspace{3pt}}
\newcommand{\artifactlink}{\url{https://doi.org/10.6084/m9.figshare.35089543}}

\begin{document}

\title{How Far Does the First Post Go? LLM and Human Diagnosis of Performance Problems Reported by FPGA HLS Developers}

\author{\IEEEauthorblockN{Yichen Li\IEEEauthorrefmark{1},
Zhenyu Qi\IEEEauthorrefmark{2},
Jiajie Wang\IEEEauthorrefmark{2},
Haotang Li\IEEEauthorrefmark{2},
Xudong Yu\IEEEauthorrefmark{3},
Zhihao Deng\IEEEauthorrefmark{4},
Yutong Zhao\IEEEauthorrefmark{5},
Sen He\IEEEauthorrefmark{2}\IEEEauthorrefmark{6}}
\IEEEauthorblockA{\IEEEauthorrefmark{1}University of Pennsylvania,
\IEEEauthorrefmark{2}The University of Arizona,
\IEEEauthorrefmark{3}Google LLC,
\IEEEauthorrefmark{4}Amazon.com, Inc.,\\
\IEEEauthorrefmark{5}California State University, Long Beach\\
lexieli@seas.upenn.edu, qzydustin@arizona.edu, jiajiewang@arizona.edu,\\
haotangl@arizona.edu, yuxudong199@gmail.com, dengzhihao2024@gmail.com,\\
Yutong.Zhao@csulb.edu, senhe@arizona.edu\\
\IEEEauthorrefmark{6}Corresponding author}}

\maketitle

\begin{abstract}
Developers who build FPGA designs with high-level synthesis (HLS) report performance problems in public threads, and about half of these problems remain undiagnosed. HLS assistants are evaluated on benchmark kernels, not on developers' own reports. We measure \emph{first-post diagnosis}: naming the root cause from the asker's first post alone, as an assistant answering at posting time must. Of 485 reported problems, we give 120 first posts whose threads settled on a cause to Claude Opus 5.5 with a codebook of root-cause mechanisms. The model names the settled cause in 70.8\% of them, and the strongest baseline evaluated out of sample, a text classifier, in 33.3\%. On 52 posts also read by two human evaluators, the model recovers 38 causes on the revised labels and the evaluators 30 and 32, but the evaluators declined to answer on 6 and 11 of them. Where they answered, the differences were not significant. Given the evaluators' own materials in a supplementary run, the model recovered as many causes as each evaluator on posts both answered, and two students with its codebook recovered at least as many causes as the model. The model's 43 high-confidence answers were right in 40 cases. Recovery is 81.2\% in the three large design families and 52.2\% in the tool family, where the cause must be attributed to the tool. Reading only the first post, the supplementary run judges 84 of 100 undiagnosed first posts at least partly sufficient to name a cause, and the evaluators 77 and 59. The first post often lets a reader name a likely mechanism, so it could serve as an entry point for an assistant that asks for more evidence when its confidence is low.
\end{abstract}

\begin{IEEEkeywords}
high-level synthesis, FPGA, performance diagnosis, root-cause analysis, large language models, empirical study
\end{IEEEkeywords}

\section{Introduction}

\noindent High-level synthesis (HLS) compiles a design written in C or C++ into FPGA hardware~\cite{cong2011hls,nane2016survey}. The tool decides the schedule, parallelism, and memory mapping, so the first synthesis result is often slower or larger than expected~\cite{lahti2019hls,cong2022hlstoday}. The developer must then trace the estimates to a cause.

Developers bring such problems to public forums, but the discussions often end without identifying a cause. Of 485 performance problems that we identified in public HLS threads, 234 (48.2\%) received a diagnosis that remained uncontradicted, while 251 did not, and 70 of the undiagnosed threads received no reply.

Existing HLS assistants generate, repair, and optimize code~\cite{xiong2024hlspilot,li2026chathls,bhandwaldar2026agents,ge2026hlsclaw}, but their evaluations emphasize compilation success and speedup on benchmark kernels~\cite{abikaram2025hlseval}, and speedup alone does not show whether a diagnosis was right. LLM root-cause analysis has been studied for cloud incidents using incident reports~\cite{roy2024rca}. To our knowledge, no study has measured whether an LLM can diagnose HLS performance problems from developers' first posts or compared its diagnoses with those of human readers.

We study \emph{first-post diagnosis}: naming the root cause of a reported performance problem from the asker's first post alone, with all replies masked. The mask matches the decision an assistant faces at posting time, when no reply exists. The task therefore measures what a reader can do with the first post at that moment; it does not claim that later replies add nothing. The reference is the \emph{settled cause}, a root-cause explanation stated in the thread and not credibly contradicted. We gave 120 diagnosed first posts to Claude Opus 5.5 with a root-cause codebook and scored its predictions mechanically. Two students diagnosed 30 of these posts with the same codebook, two evaluators read 100 diagnosed and 100 undiagnosed first posts with a one-line glossary of mechanisms, and a supplementary run gave the model the evaluators' posts and materials.

The four research questions follow the decisions of such an assistant. RQ1 asks how often the LLM names the settled cause from the first post alone. RQ2 asks how the LLM's diagnoses compare with those of human readers of the same posts, under each reader's protocol. RQ3 asks when a diagnosis can be trusted and when the assistant should ask for more evidence. RQ4 asks how much of the undiagnosed half such an assistant could reach.

The LLM recovers 85 of 120 settled causes, against 40 for the strongest baseline evaluated out of sample (RQ1). Where the evaluators named a cause, its recovery does not differ significantly from theirs, and the students recovered at least as many causes (RQ2). High stated confidence marks its most reliable answers, and recovery falls in the tool family and where the human responder also needed more than the post (RQ3). For the undiagnosed half, every reader judges most first posts at least partly sufficient for a likely cause (RQ4).

This paper contributes a first-post diagnosis task with 234 settled causes and 120 sampled threads, with masking and scoring scripts, provided with the model outputs and the human responses. The corpus, its labels, and the root-cause codebook come from a broader empirical study of the same threads by the authors; here they serve as the reference for diagnosis. We compare the LLM with baselines that ignore or read the post's text and with four human readers under stated protocols, characterize when a first-post diagnosis can be trusted, and assess its reach into undiagnosed problems.

\section{Background}

\noindent High-level synthesis (HLS) translates C or C++ programs into register-transfer-level (RTL) hardware by scheduling operations into clock cycles, binding operations to hardware resources, and generating interfaces~\cite{coussy2009introduction,cong2011hls}. Developers control this process through source-level transformations and directives, including \texttt{PIPELINE}, \texttt{UNROLL}, and \texttt{ARRAY\_PARTITION}~\cite{xilinx2020ug902,amd2024ug1399,schafer2020dse}. The HLS report gives the scheduled latency, the initiation interval (II) at which a pipelined loop accepts new inputs, estimated resource utilization (LUT, FF, BRAM, DSP), and an estimated clock period.

Data dependencies and hardware resources bound HLS performance. A pipelined loop's II is bounded by loop-carried dependencies and available memory ports~\cite{rau1994iterative,zhang2013sdcmodulo}. A floating-point accumulation, for example, chains successive iterations through a multi-cycle adder and prevents II = 1~\cite{definelicht2021transformations}, and array partitioning relieves port conflicts at a cost in resources~\cite{wang2013memory}. The report does not capture everything. Utilization and timing change in downstream synthesis and place-and-route~\cite{dai2018qor,zhao2019congestion}, stalls on finite FIFO channels may appear only in co-simulation or on hardware~\cite{amd2024ug1399,chi2021tapa}, and some discrepancies come from tool defects or limitations~\cite{herklotz2021hlsreliability}. A diagnosis may therefore need evidence beyond the source code.

\section{Study Design}
\label{sec:design}

\begin{figure}[t]
\centering
\includegraphics[width=\linewidth]{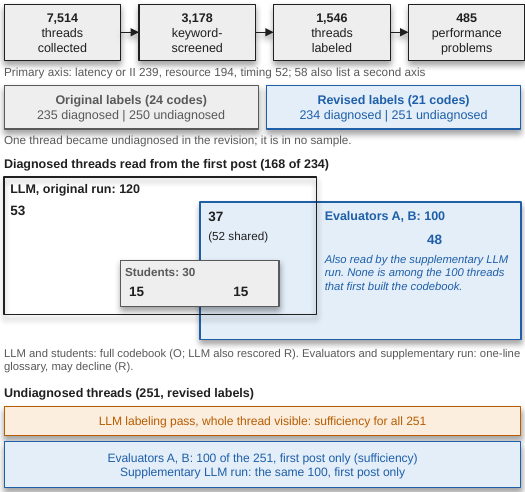}
\caption{Study pipeline and samples. Counts are threads; numbers inside the sets count the threads in each region. The line under the sets gives each reader's instrument and the label version used for scoring: original codebook (O) or revised labels (R).}
\label{fig:overview}
\end{figure}

\noindent Fig.~\ref{fig:overview} shows the study. LLM agents labeled a sample of public threads; we kept the performance problems and gave first posts to three kinds of reader: an LLM, two students, and two evaluators. Every result names the label version on which it is scored.

\subsection{Corpus, Axes, and Settled Causes}
\label{sec:corpus}
\noindent
We collected 7,514 public threads dated June 2011 to October 2026 from three sources: the HLS board of the AMD Adaptive Support forum (6,469 threads); the issue trackers of four open-source HLS projects, hls4ml~\cite{duarte2018hls4ml}, FINN~\cite{umuroglu2017finn}, Vitis\_Accel\_Examples, and Vitis-HLS-Introductory-Examples (924 issues); and Stack Overflow questions tagged vivado-hls, vitis-hls, or high-level-synthesis (121 questions). Keyword screening of titles and first posts identified 3,178 candidates. LLM agents labeled a stratified random sample of 1,200 forum candidates and all 346 flagged issues and questions, yielding 1,546 labeled threads, of which 485 report a performance problem: 406 forum threads, 68 issues, and 11 questions.

Each performance problem has one primary axis: latency (including II and throughput), resource utilization, or timing (clock period, Fmax, slack). The labeling protocol assigns the axis the asker leads with and records any other axis the thread mentions. The axis therefore describes the reported symptom, not its cause: a timing failure produced by a directive that targets II counts as timing when the asker leads with the clock. Of the 485 problems, 239 are latency, 194 resource, and 52 timing problems; 58 also mention a second axis, 13 of them involving both latency and timing. On 108 checked problems, both students agreed with the recorded primary axis in 105 cases ($\kappa=0.96$).

A thread is \emph{diagnosed} when a participant states a root-cause explanation that nobody credibly contradicts; this explanation is the \emph{settled cause}. Under the revised labels (Section~\ref{sec:labels}), 234 threads are diagnosed. In 137 of them the asker confirmed the cause through a working fix or an accepted explanation; in the other 97 the explanation stood uncontradicted. A settled cause is \emph{developer-caused} when the intended behavior is achievable in the same tool version by changing the developer's code, directives, or settings, and \emph{tool-caused} when the thread confirms a tool defect or limitation. It is \emph{source-visible} when source-level information in the thread identifies it without the synthesis report. Attribution and visibility are separate dimensions. Of the 234 settled causes, 189 are developer-caused, 41 tool-caused, and 4 undetermined; 133 are source-visible and 87 visible only in the report.

\subsection{Labeling, Codebook, and Validation}

\noindent LLM agents running Claude Opus 5.5 (Anthropic) labeled the threads under a written protocol, at the setting that the Claude interface labels Extra; no machine-level record of the model snapshot or setting was kept. Each label required a verbatim quote of at most 200 characters and the thread URL. The agents recorded whether a thread reported a performance problem, its axes, and whether it reached a diagnosis, and, for diagnosed problems, a root-cause code, the developer or tool attribution, who stated the cause, and its visibility.

LLM agents also built the root-cause codebook, in three passes. Two agents wrote a free-text cause for each of the first 100 diagnosed threads in random order, and the coordinating agent grouped these causes into 21 codes. Three agents applied the codes to the other 135 diagnosed threads and proposed changes; 27 changes and notes were logged with the threads that triggered them, and three codes were added. The first 100 threads were then relabeled with the final 24 codes, and 8 of their codes changed.

Two students, co-authors who had not taken part in the automated labeling, checked subsets of the labels without access to them. On 160 threads, their agreement on whether a performance problem was reported reached Cohen's $\kappa=0.99$~\cite{cohen1960kappa}, and their agreement with the LLM labels 0.90 to 0.91. On 60 diagnosed threads, their root-cause codes agreed at $\kappa=0.84$, and with the LLM labels at 0.82 to 0.88.

\subsection{Two Label Versions}
\label{sec:labels}

\noindent The \emph{original codebook} contains 24 codes: 20 root-cause mechanisms, one residual code, two codes for tool defect and tool limitation, and one for code-generator configuration. Under these labels, 235 of the 485 problems are diagnosed. The LLM and the students used this codebook, and their results as run are scored against it. Excluding the residual code, the codes form six families: \emph{loops and scheduling}; \emph{storage and memory access}; \emph{operators and binding}, covering operator costs, data types, and resource binding; \emph{interface and dataflow}; \emph{directive use}, covering missing or misapplied directives and generator configuration; and the \emph{tool} family, covering tool defects, limitations, and estimates contradicted by implementation. The first four are the \emph{design families}, and the first three, the \emph{three large design families}, cover 158 of the 235 diagnosed problems.

The \emph{revised labels} resulted from an expert review by the first author of all code definitions and of the 98 diagnoses without a confirmed fix. The review and the revised labels date from October 30 and 31, 2026, six days after the inference run (Section~\ref{sec:llmrun}). The reviewer had seen aggregate results in a draft but not the per-thread inferences, and we make no blinding claim. The revision separates mechanisms from attribution: the tool-defect and tool-limitation codes became attribution values (the 41 tool-attributed causes are 25 limitations, 8 defects, and 8 misleading estimates), generator configuration became a separate field, three codes were renamed, and one thread lost its diagnosis; that thread is in no sample. The tool family gives way to an \emph{estimate mismatch} family, leaving 234 diagnosed problems. Corpus statistics and the evaluators' results use the revised labels.

We rescore the LLM's original predictions against the revised mechanisms without rerunning the model. The renamed codes map directly, while 14 predictions use a tool or generator code with no revised counterpart and count as misses. Of the 85 original hits, 74 remain hits and 11 are lost, all of them tool or generator predictions; 8 posts become hits because the revision relabeled the thread with the mechanism the LLM had named (6 former tool codes, 1 generator code, 1 recoded mechanism), giving 82. This retrospective rescoring is not a new experiment, and the two scores measure agreement with different label definitions.

\subsection{First-Post Diagnosis by the LLM}
\label{sec:llmrun}

\noindent We sampled 120 of the 235 diagnosed threads, stratified by axis (54 latency, 49 resource, and all 17 timing problems; fixed seed). Each input held only the thread's title, date, stated tool version, and first post. The posts have a median length of 153 words, and 57 quote at least one line from a synthesis report. Thirty-nine posts contain the \emph{full design} (the code under discussion with its directives and declarations, or a generator's model and configuration), 41 contain \emph{part of the design} (at least one source statement, directive, or configuration line), and 40 contain \emph{no code}. Two automated coding passes agreed on this property for 98 posts, and a third automated pass adjudicated the other 22 against the public posts without the diagnostic results; no human verified these 22 labels.

In one post, for example, the asker pipelines a floating-point accumulation at II$=$1, reports that the tool cannot meet it, and the LLM names a loop-carried dependence through the multi-cycle adder, which is the settled cause. We ran the experiment on October 24, 2026, with the same model and setting as the labeling. Three inference agents that had not taken part in labeling each received 40 masked posts and an inference version of the original codebook without example threads, thread identifiers, or per-code counts. For each post, an agent described the likely cause, selected one code, gave the developer or tool attribution and the axis, stated its confidence (high, medium, or low), and named any information it still needed. The inference file and its hash were recorded before any full thread was opened for scoring. A script then compared each predicted code with the settled cause's code; an exact match counted as a recovery, and the one post without an inference counted as a miss. After scoring, agents recorded from the full threads what each first post contained and how the thread reached its diagnosis.

\subsection{Human Readers}
\label{sec:humans}

\noindent Two students independently diagnosed 30 of the 120 masked posts (10 per axis) with the LLM's inputs and inference codebook. Two evaluators familiar with HLS independently read 200 first posts: 100 randomly drawn diagnosed threads and 100 undiagnosed threads stratified by axis (50, 36, and 14). Posts came in random order, without diagnosis status, labels, or model outputs. Without search or AI assistance, each evaluator judged whether a competent HLS engineer could name the cause from the first post (yes, partly, or no) and, for yes or partly, described the cause, could pick one of the 21 revised codes from a one-line glossary, and stated a confidence. The evaluators had no full codebook, could decline to name a cause, and are scored against the revised labels. Images and attachments, present in 54 of the 200 posts, were not collected, and two posts lacked body text.

The samples overlap (Fig.~\ref{fig:overview}). Fifty-two of the evaluators' diagnosed posts are in the LLM's sample, and 15 of these are also among the students' 30. The evaluators' diagnosed set was drawn with the seed that ordered the codebook passes, and as a result it contains none of the 100 threads from which the codebook was first built. All four human readers are co-authors of this paper who knew the study's aims. Each worked alone with materials that hid the labels and model outputs, but they are not external evaluators, and because we do not report which co-author served as which reader, their independence from the label revision by the first author is not established.

\subsection{Supplementary Run with the Evaluators' Materials}
\label{sec:supp}

\noindent After review, we ran the model once more on the evaluators' 200 posts with their materials: the same post files, their instructions without the parts addressed to a person, and their glossary, with the same option to decline. The run used Claude Opus 5.5 through Claude Code subagents at effort setting \texttt{xhigh}, not the October interface. Twenty fresh contexts each read ten posts in a fixed random order. The environment held no labels, the prompt allowed only reading the listed files and writing one answer file, and each context made exactly the twelve tool calls this allowed. Inputs, prompt, and scoring script were frozen before the run. We report it as supplementary. Matched materials narrow the instrument difference but do not remove every difference between the model and human readers.

\subsection{Baselines and Statistics}
\label{sec:baselines}

\noindent We compare the LLM with two kinds of baseline on the original codebook. Frequency baselines predict the most frequent code overall, within the problem's axis, or within the axis and the report field the asker cites; the last two read the axis and field labels of the full-thread labeling pass, which the LLM had to infer, so their inputs are privileged. Text baselines read only the first post: TF-IDF with logistic regression, and BM25~\cite{robertson2009bm25} nearest neighbors (the top neighbor, or a score-weighted vote of the top five). We use three protocols. An \emph{in-sample} fit uses all 235 diagnosed threads, including the evaluated one, and is descriptive only. \emph{Leave-one-out} removes the evaluated thread. The third trains on the 115 diagnosed threads outside the sample; 10 test posts then belong to codes without a training example. Settings were fixed before scoring, and the regularization of the logistic regression is also chosen by cross-validation within the training threads. We report 95\% Wilson intervals~\cite{wilson1927interval}, Fisher's exact test for independent proportions, and the exact McNemar test with Newcombe intervals~\cite{newcombe1998paired} for paired comparisons, with Holm's adjustment across the baseline comparisons.

\section{RQ1: Effectiveness}
\label{sec:rq1}

\begin{table}[t]
\caption{Recovery of settled causes on the 120 sampled first posts, original codebook unless marked. Baselines give recoveries out of 120 under three protocols (Section~\ref{sec:baselines}).}
\label{tab:rq1}
\centering
\footnotesize
\setlength{\tabcolsep}{2pt}
\begin{tabular*}{\columnwidth}{@{\extracolsep{\fill}}lrrr@{}}
\toprule
\multicolumn{4}{@{}l}{\emph{LLM, $k/n$ and \% [95\% CI]}} \\
\quad \textbf{Exact code} & \multicolumn{3}{r@{}}{\textbf{85/120, 70.8 [62.2, 78.2]}} \\
\quad Exact code or same family & \multicolumn{3}{r@{}}{90/120, 75.0 [66.6, 81.9]} \\
\quad Primary or secondary code & \multicolumn{3}{r@{}}{96/120, 80.0 [72.0, 86.2]} \\
\quad Mechanism, revised labels (rescored) & \multicolumn{3}{r@{}}{82/120, 68.3 [59.6, 76.0]} \\
\midrule
Baseline & In-sample & Leave-one-out & 115-train \\
\midrule
\multicolumn{4}{@{}l}{\emph{Frequency, no text}} \\
\quad Most frequent code & 13 & 13 & 10 \\
\quad By axis$^{\dagger}$ & 31 & 26 & 16 \\
\quad By axis and report field$^{\dagger}$ & 33 & 22 & 25 \\
\multicolumn{4}{@{}l}{\emph{Text of the first post}} \\
\quad TF-IDF, logistic regression & -- & 27 & 32 \\
\quad \quad C tuned on training threads & -- & -- & \textbf{40} \\
\quad BM25, top neighbor & -- & 33 & 29 \\
\quad BM25, vote of top five & -- & 34 & 27 \\
\bottomrule
\multicolumn{4}{@{}p{\columnwidth}@{}}{\scriptsize $^{\dagger}$Reads the axis and report-field labels of the full-thread labeling pass. Ties go to the code listed first; random tie-breaking changes the expected count by at most three. Under 115-train, 10 test posts have codes absent from training. The tuned classifier was run only under 115-train.}
\end{tabular*}
\end{table}

\rqline{RQ1}{How often does the LLM name the settled cause from the first post alone?}

\noindent The LLM recovers the settled cause in 85 of 120 first posts (70.8\% [62.2, 78.2]; Table~\ref{tab:rq1}). Accepting the thread's secondary code raises the count to 96, and accepting any code in the same family to 90.

The strongest baseline evaluated out of sample, a TF-IDF classifier trained on the 115 diagnosed threads outside the sample with its regularization chosen on those threads, recovers 40 causes (33.3\% [25.5, 42.2]). On the same posts, the LLM recovers 50 causes that the classifier misses, and the classifier 5 that the LLM misses (exact McNemar $p<10^{-9}$; difference +37.5 points [+26.8, +46.7]). Under leave-one-out, the best text baseline, a BM25 vote of the five nearest threads, recovers 34, and the best frequency baseline recovers 26 (21.7\%), although it reads the problem's axis from the full thread. Each of the 40 comparisons of the baseline run with the LLM (two label versions, three training sets) keeps $p<10^{-6}$ after Holm adjustment.

The other two protocols answer different questions. The in-sample frequency baselines reach 33 recoveries but count the evaluated thread in their own training data, so they only describe the label distribution. The 115-train protocol works against the text baselines, since 10 test posts belong to codes with no training example; removing the two training threads that share a title or much of their text with a test post lowers the classifier from 40 to 36. On the revised labels, the strongest baseline, the BM25 top neighbor under leave-one-out, recovers 46 against the LLM's rescored 82.

Recovery is similar for latency or II problems (39/54) and resource problems (36/49), and lower for timing problems (10/17). The LLM recovers none of the five cases labeled \emph{directive absent or misapplied} (Section~\ref{sec:families}).

The result holds under other scoring rules and without posts that state the answer. Rescored with the original tool codes kept, the predictions recover 79 causes. Ten first posts already state the settled cause, and the LLM recovers nine; without them it recovers 76 of 110 (69.1\%). Without all 28 threads in which the asker stated the cause, in the first post or later, it recovers 66 of 92 (71.7\%).

\answer{RQ1}{The LLM recovers the settled cause from 70.8\% of first posts; the strongest baseline evaluated out of sample, a text classifier, recovers 33.3\%. Excluding posts that already state the cause leaves 69.1\%.}

\section{RQ2: LLM and Human Readers}
\label{sec:rq2}

\begin{table}[t]
\caption{Paired comparisons of the LLM with human readers on posts both read. Recoveries of the settled cause; $p$, exact McNemar test; $\Delta$, LLM minus reader in points with a Newcombe 95\% interval (the exact test is the more conservative). O, original codebook as run; R, revised labels.}
\label{tab:rq2}
\centering
\footnotesize
\setlength{\tabcolsep}{2pt}
\begin{tabular*}{\columnwidth}{@{\extracolsep{\fill}}lrrrrr@{}}
\toprule
Reader & $n$ & LLM & Reader & $p$ & $\Delta$ [95\% CI] \\
\midrule
\multicolumn{6}{@{}l}{\emph{October run, codebook}} \\
\quad Student 1 (O) & 30 & 23 & 26 & 0.25 & $-$10.0 [$-$23.2, 1.5] \\
\quad Student 2 (O) & 30 & 23 & 25 & 0.50 & $-$6.7 [$-$18.1, 3.5] \\
\quad Evaluator A (R) & 52 & 38 & 30 & 0.057 & 15.4 [1.8, 28.2] \\
\quad \quad A named one & 46 & 35 & 30 & 0.23 & 10.9 [$-$3.0, 24.3] \\
\quad Evaluator B (R) & 52 & 38 & 32 & 0.18 & 11.5 [$-$2.2, 24.7] \\
\quad \quad B named one & 41 & 31 & 32 & 1.00 & $-$2.4 [$-$15.4, 10.5] \\
\multicolumn{6}{@{}l}{\emph{Supplementary run, evaluators' materials (R)}} \\
\quad Evaluator A & 100 & 72 & 68 & 0.48 & 4.0 [$-$4.3, 12.2] \\
\quad \quad Both named one & 90 & 67 & 67 & 1.00 & 0.0 [$-$7.7, 7.7] \\
\quad Evaluator B & 100 & 72 & 64 & 0.13 & 8.0 [$-$1.1, 16.9] \\
\quad \quad Both named one & 84 & 64 & 64 & 1.00 & 0.0 [$-$8.8, 8.8] \\
\bottomrule
\end{tabular*}
\end{table}

\rqline{RQ2}{How does the LLM compare with human readers of the same first posts?}

\noindent Unconditional recovery mixes how often a reader commits to a mechanism with how often the committed answer is right, and the readers differ in both. Of their 100 diagnosed posts, evaluator A named a mechanism for 92 and recovered the settled cause in 68 (73.9\% of those named), and evaluator B named one for 85 and recovered 64 (75.3\%). The LLM's October predictions carry a revised mechanism for 105 of its 120 posts and recover 82 (78.1\%), on different posts.

On the 52 posts shared with both evaluators, the LLM recovers 38 causes, A 30, and B 32 (Table~\ref{tab:rq2}), and part of the LLM's lead comes from posts that an evaluator declined: A declined 6 and B 11, and the LLM recovered 3 and 7 of them. Where A named a mechanism, the LLM recovers 35 of 46 against A's 30 ($p=0.23$); where B named one, 31 of 41 against B's 32 ($p=1.0$). The intervals admit differences of up to 24 points, so the absence of a significant difference does not show that the readers are equivalent.

The two students, who had the LLM's codebook, recovered 26 and 25 of their 30 posts against the LLM's 23, and the LLM recovered no cause that either student missed. Rescored on the revised mechanisms, the counts are 25, 24, and 24.

The supplementary run gives the model the evaluators' glossary and option to decline instead of the codebook. The model named a mechanism for 95 of the 100 diagnosed posts and recovered 72 (75.8\% of those named), against 68 and 64 for the evaluators. Where the model and an evaluator both named a mechanism, the counts are equal: 67 of 90 against A and 64 of 84 against B. On the 52 shared posts, this run recovers 33 causes against the October run's 38 ($p=0.23$), so the October lead over the evaluators does not reappear; the instrument, the environment, and run-to-run variation could each contribute, and one run of each cannot separate them.

The readers missed different posts. Of the 14 shared posts that both evaluators missed, the LLM recovered 5, and at least one evaluator recovered 5 of the 14 that the LLM missed, so at least one of the three recovered 43 of 52 (82.7\%). These unions are retrospective and combine readers with different instruments: they show that the errors differ, not what a developer working with the model would achieve.

\answer{RQ2}{Where the evaluators named a mechanism, the LLM's recovery did not differ significantly from theirs, and with the evaluators' materials the model recovered the same number of causes as each evaluator where both answered. The students recovered at least as many causes as the LLM. The data do not show an advantage of the LLM over these readers and are too small to show equivalence.}

\section{RQ3: Reliability}
\label{sec:rq3}

\rqline{RQ3}{When can a first-post diagnosis be trusted?}

\subsection{Confidence and Evidence}

\begin{table}[t]
\caption{Recovery of the settled cause by stated confidence and by properties of the settled cause. LLM rows: 120 posts, original codebook. Evaluator rows: diagnosed posts with a mechanism chosen, revised labels.}
\label{tab:reliability}
\centering
\footnotesize
\setlength{\tabcolsep}{4pt}
\begin{tabular*}{\columnwidth}{@{\extracolsep{\fill}}lrr@{}}
\toprule
 & $k/n$ & \% [95\% CI] \\
\midrule
\multicolumn{3}{@{}l}{\emph{Stated confidence}} \\
\quad LLM, high & 40/43 & 93.0 [81.4, 97.6] \\
\quad LLM, medium & 34/54 & 63.0 [49.6, 74.6] \\
\quad LLM, low & 11/22 & 50.0 [30.7, 69.3] \\
\quad Evaluator A, high & 41/48 & 85.4 [72.8, 92.8] \\
\quad Evaluator A, medium & 21/35 & 60.0 [43.6, 74.4] \\
\quad Evaluator A, low & 6/9 & 66.7 [35.4, 87.9] \\
\quad Evaluator B, high & 41/52 & 78.8 [66.0, 87.8] \\
\quad Evaluator B, medium & 22/32 & 68.8 [51.4, 82.0] \\
\quad Evaluator B, low & 1/1 & 100.0 [20.7, 100.0] \\
\multicolumn{3}{@{}l}{\emph{LLM, by the settled cause}} \\
\quad Developer-caused & 75/99 & 75.8 [66.5, 83.1] \\
\quad Tool-caused & 10/21 & 47.6 [28.3, 67.6] \\
\quad Source-visible & 50/65 & 76.9 [65.4, 85.5] \\
\quad Visible only in the report & 29/48 & 60.4 [46.3, 73.0] \\
\bottomrule
\end{tabular*}
\end{table}

High stated confidence marks the LLM's most reliable diagnoses but does not guarantee them. The LLM recovers the settled cause in 40 of the 43 posts where it stated high confidence (93.0\%), in 34 of 54 at medium, and in 11 of 22 at low (Table~\ref{tab:reliability}). High-confidence predictions are right more often than the rest ($p < 0.001$), and only 3 of the 35 misses carry high confidence.

For the evaluators and the supplementary run, high confidence is also right more often than medium; the evaluators' few low-confidence answers do not follow the order. Evaluator A recovers the thread's mechanism in 41 of 48 posts rated high and 21 of 35 rated medium, and evaluator B in 41 of 52 and 22 of 32. The supplementary run recovers 32 of 33 causes at high confidence, 31 of 44 at medium, and 9 of 18 at low. The gap between high and medium is widest for the October run and narrowest for B.

Recovery is higher for developer-caused problems and, without a significant difference, for source-visible ones. The LLM recovers 75 of the 99 developer-caused problems and 10 of the 21 tool-caused ones ($p = 0.016$; 72 of 96 against 12 of 22 under the revised attribution, $p = 0.070$). It recovers 50 of the 65 source-visible causes and 29 of the 48 visible only in the synthesis report ($p = 0.065$).

Recovery drops where the human responder also needed more than the post. When the responder in the thread asked for more information or ran the design, the LLM recovers 10 of 20 causes, against 47 of 58 when the responder answered from the posted code alone ($p = 0.017$). In the other 42 threads, where the responder read the cause from the report or the asker reached it alone, it recovers 28. The LLM's own requests agree: in its 35 misses it usually asked for tool output (24 posts) or more code or configuration (18), while in 26 of its 85 recoveries it asked for nothing more.

Recovery does not require posted code: it is 30 of 40 for posts without code, 28 of 41 for posts with part of the design, and 27 of 39 for posts with the full design. In 22 of the 40 no-code posts, the LLM worked from the asker's prose description alone and recovered 17 causes.

\subsection{Root-Cause Families}
\label{sec:families}

\begin{table}[t]
\caption{Recovery by root-cause family. Top: original families, LLM as run on its 120 posts, with diagnosed threads in the corpus (Diag.) and the recovered share of high-confidence predictions (High conf.). Bottom: revised families on the 52 posts read by the LLM and both evaluators; in parentheses, the posts where the evaluator named a mechanism.}
\label{tab:families}
\centering
\footnotesize
\setlength{\tabcolsep}{3.5pt}
\begin{tabular*}{\columnwidth}{@{\extracolsep{\fill}}lrrrr@{}}
\toprule
\multicolumn{5}{@{}l}{\emph{Original families (LLM, 120 first posts)}} \\
Family & Diag. & Rec. & \% & High conf. \\
\midrule
Loops and scheduling & 70 & 29/36 & 80.6 & 20/20 \\
Storage and memory access & 52 & 19/23 & 82.6 & 11/11 \\
Operators and binding & 36 & 17/21 & 81.0 & 6/6 \\
Interface and dataflow & 17 & 5/7 & 71.4 & 2/2 \\
Tool & 44 & 12/23 & 52.2 & 1/3 \\
Directive use & 14 & 2/8 & 25.0 & 0/1 \\
Other (residual) & 2 & 1/2 & 50.0 & 0/0 \\
\midrule
\multicolumn{5}{@{}l}{\emph{Revised families (52 shared posts)}} \\
Family & Posts & LLM & A & B \\
\midrule
Loops and scheduling & 23 & 17 & 14 (19) & 15 (19) \\
Storage and memory access & 11 & 10 & 6 (10) & 9 (10) \\
Operators and binding & 10 & 7 & 8 (10) & 6 (7) \\
Interface and dataflow & 5 & 3 & 2 (4) & 2 (3) \\
Estimate mismatch & 3 & 1 & 0 (3) & 0 (2) \\
\bottomrule
\end{tabular*}
\end{table}

Recovery is even across the three large design families (65/80, 81.2\% [71.3, 88.3]; Table~\ref{tab:families}) and lower in the tool family (12/23, 52.2\%; $p = 0.012$) and directive use (2/8). Interface and dataflow, the fourth design family, stands at 5/7.

All 39 high-confidence predictions in the four design families recover the settled cause (95\% lower bound 91.0\%). The three high-confidence misses fall in the tool family (two) and in directive use (one), where high confidence is also rarer: the LLM states it for 3 of the 23 tool-family posts, against 37 of the 80 posts in the three large design families.

The tool family requires two judgments: \emph{mechanism recognition}, naming what in the design produces the symptom, and \emph{tool attribution}, deciding that the tool is responsible. The original codebook allows one code per post, so only attribution counts in this family, and attribution is where the LLM misses: in 10 of its 11 misses it names a design mechanism, in 6 of them the one that the revised labels assign. In 22 of the 23 threads, the settled cause is visible only in the report or in co-simulation. The LLM attributes sparingly, naming the tool as responsible in 14 posts and being right in 11, while 21 of its 120 problems are tool-caused. The evaluators, asked only for the mechanism, recover it in 16 and 14 of the 23 tool-caused posts among their 100, about as often as in developer-caused posts (50 and 49 of 75). The family's lower recovery therefore appears to reflect attribution more than recognition.

Directive use marks a limit of a reference with one label per thread. All 8 posts in this family contain code, and 7 of the 8 causes are source-visible. In the 5 threads coded \emph{directive absent or misapplied}, the thread names the missing directive, while the LLM names what its absence leaves in place, a memory port conflict in 3 of them, and in 2 the LLM's code is the thread's recorded secondary cause. In such cases both readings describe the same source, yet the single-label reference counts one as a miss.

On the 52 shared posts, the evaluators show a family profile similar to the LLM's. The three large design families hold 44 of these posts, and the LLM recovers 34, A 28, and B 30 (Table~\ref{tab:families}). All three do worse on the 8 interface, dataflow, and estimate posts, recovering 4, 2, and 2. These causes can show only at run time or after implementation. Part of the lower recovery on timing comes from the family mix: 7 of the 17 timing problems are in the tool family, and the LLM recovers 3 of them.

\answer{RQ3}{High-confidence diagnoses recover the settled cause in 40 of 43 cases, so high confidence marks likely, not certain, diagnoses. Recovery is higher for developer-caused problems, reaches 81.2\% in the three large design families, and falls to about half in the tool family and where the human responder also needed more than the post.}

\section{RQ4: Reach}
\label{sec:rq4}

\begin{table}[t]
\caption{The undiagnosed half: how the threads end, and how many of 100 first posts each reader judges at least partly sufficient to name a cause (fully sufficient in parentheses). The first-post LLM row is the supplementary run; only the labeling pass had read the whole thread.}
\label{tab:reach}
\centering
\footnotesize
\setlength{\tabcolsep}{4pt}
\begin{tabular*}{\columnwidth}{@{\extracolsep{\fill}}lrr@{}}
\toprule
\multicolumn{3}{@{}l}{\emph{Undiagnosed threads}} \\
 & $k/n$ & \% [95\% CI] \\
\midrule
\quad Received no reply & 70/251 & 27.9 [22.7, 33.7] \\
\quad A responder requested something & 73/181 & 40.3 [33.5, 47.6] \\
\quad \quad The asker supplied all of it & 17/73 & 23.3 [15.1, 34.2] \\
\quad \quad A requested report was supplied & 3/22 & 13.6 [4.7, 33.3] \\
\quad Ends with the asker silent & 83/181 & 45.9 [38.8, 53.1] \\
\quad Ends with the responder silent & 55/181 & 30.4 [24.2, 37.4] \\
\midrule
Reader of the first post & Undiagnosed & Diagnosed \\
\midrule
\quad Evaluator A & 77 (37) & 92 (58) \\
\quad Evaluator B & 59 (15) & 85 (41) \\
\quad LLM, first post only & 84 (22) & 96 (60) \\
\quad LLM labeling pass, whole thread read & 70 (12) & 87 (50) \\
\bottomrule
\end{tabular*}
\end{table}

\rqline{RQ4}{How much of the undiagnosed half could first-post diagnosis serve?}

\noindent Half of the reported problems remain undiagnosed, and most of those threads end in silence (Table~\ref{tab:reach}): 70 of the 251 received no reply, and the other 181 ended with the asker silent in 83 and with the responder silent in 55. Askers supplied everything requested in 17 of 73 threads and a requested synthesis report in 3 of 22. The undiagnosed share is highest on the timing axis (35 of 52, against 125 of 239 for latency and 91 of 194 for resource).

For the undiagnosed half, the evidence is a judgment of sufficiency, since only threads with a settled cause can be scored. The two evaluators judged most undiagnosed first posts at least partly sufficient to name a cause, but fewer than diagnosed ones (Table~\ref{tab:reach}; $p = 0.005$ and $p < 0.001$ for fully sufficient posts). The difference remains on the 144 posts that were collected complete ($p \le 0.023$ for both judgments and both evaluators). The evaluators differ in strictness, B giving the lower judgment in 68 of their 75 disagreements (three-level Cohen's $\kappa = 0.43$), so we report both. The evaluators thus judge undiagnosed posts less informative, yet most of them at least partly sufficient for a likely cause.

The two model readings answer different questions. The supplementary run read only the first post, as the evaluators did; its binary judgments agree with A's on 85 undiagnosed posts ($\kappa=0.53$) and with B's on 75 ($\kappa=0.43$), and it calls 25 posts sufficient that B does not. The labeling pass judged the first post after reading the whole thread, including any later request for information, so it is not a first-post reading. Sufficiency is a judgment, not a recovery: no reference exists for these posts, and a model may call a post sufficient because it tends to answer.

One undiagnosed thread shows such a post. The asker pastes a double-precision loop nest with the running sum \texttt{res[i] = res[i] + tmp} and the tool's warning that it cannot enforce a carried dependence at II$=$4 between two \texttt{dadd} operations, which names the mechanism of the accumulation example in Section~\ref{sec:llmrun}. The only reply suggests partitioning the arrays, a remedy for a different mechanism, and the asker never returns.

\answer{RQ4}{Of 485 problems, 251 go undiagnosed, 70 with no reply. Readers of the first post alone judge 59 to 84 of 100 such posts at least partly sufficient to name a cause; these readers and the whole-thread labeling pass all rate them below diagnosed posts.}

\section{Implications for AI-Assisted Performance Engineering}
\label{sec:implications}

\noindent An assistant that answers the first post could reach problems that get no diagnosis today. For the 70 threads that never received a reply and the 138 that ended in silence, a diagnosis at posting time is the only one the asker would have had. Of the 189 developer-caused settled causes, 183 have a mechanism that the revised labels record as documented in the tool's user guides or library documentation.

Stated confidence gives the assistant a routing rule. It can offer the cause as likely when its confidence is high, since 3 of 43 such answers were wrong here, and otherwise ask for the item that its misses most often lacked, a per-loop report or a schedule view (Section~\ref{sec:rq3}). The request has to come early: in the undiagnosed threads, askers supplied a requested report in 3 of 22 cases and 83 fell silent (Section~\ref{sec:rq4}), whereas an assistant can ask while the asker is still writing. Because the LLM and the evaluators missed different posts (Section~\ref{sec:rq2}), a model's answer may also serve as a second reading next to a human responder, a use that this study did not test.

The family profile tells the assistant what to do with each kind of cause. For causes in the three large design families, two thirds of the diagnosed problems, it can name the mechanism and point to the documented remedy. For a symptom that may be the tool's doing, it should name the design mechanism and state which evidence would attribute the problem to the tool: a run in another tool version or an implementation result. For interface, dataflow, and estimate problems, it should first ask for the co-simulation or implementation result.

First-post diagnosis is also an evaluation target for HLS assistants. Current benchmarks score generated or optimized kernels~\cite{abikaram2025hlseval}, whereas this task scores whether an assistant can explain a developer's own problem against a reference set, frequency and text baselines, and human recovery rates. Its scoring should credit mechanism recognition and tool attribution separately, accept both a missing directive and the mechanism it exposes, and report how often a reader declines.

\section{Threats to Validity}
\label{sec:threats}

\emph{Construct.} The reference is the cause each thread settled on, which we did not verify by synthesis; 97 of the 234 settled causes stand uncontradicted rather than confirmed. The LLM recovers 51 of 75 confirmed causes and 34 of 45 uncontradicted ones in its sample, and the expert review of the 98 uncontradicted diagnoses under the original labels agreed with 50 outright, found 34 more plausible, disagreed with 11, and could not judge 3. Scoring compares the chosen code with the reference code, so it does not independently establish that every free-text explanation is correct: a reader who picks the right code for the wrong reason counts as recovering the cause. Choosing one code from a codebook is easier than naming a cause without one, so the rates describe closed-set diagnosis, and readers with different instruments and options to decline are compared as equipped (Section~\ref{sec:rq2}). The axis records the symptom the asker leads with, not its cause, and the tool attribution merges limitations, defects, and misleading estimates.

\emph{Internal.} One model, Claude Opus 5.5, produced the labels, built the codebook, and diagnosed the posts, so a shared inductive bias may raise the agreement between labels and predictions; no model from another family was run. Two students checked subsets of the labels, and one expert, the first author, revised them. Every diagnosed thread shaped the codebook, so no thread is held out. Threads among the first 100 that built it are recovered in 40 of 54 cases and the others in 45 of 66 ($p=0.55$); the 16 sampled threads named in the change log are recovered in 9, and all 52 shared posts come from the second pass. The threads are public and date back to 2011, so the model may have seen some in training. Its training data end in June 2026~\cite{anthropic2026opus55}, and only 3 of the 120 sampled posts are later, too few to test contamination; the human readers give a reference point that does not depend on the model's training data. Each October agent read 40 posts in one context, so its predictions are not independent. Each condition ran once, and the two runs used different environments: the Claude interface at Extra, with no machine record of the snapshot, and Claude Code at \texttt{xhigh}; their five-post difference on the shared posts ($p=0.23$) may come from the run, the environment, or the instrument. The human readers are co-authors (Section~\ref{sec:humans}), and the students had checked labels on the full threads of 18 of their 30 posts. Results for interface and dataflow (7 posts), directive use (8), and the residual code (2) are descriptive, and the subgroup tests of Section~\ref{sec:rq3} are exploratory and unadjusted.

\emph{External.} The results hold for the population sampled: developers who post about AMD HLS tools on the vendor's forum, in four repositories, and under three Stack Overflow tags, with 406 of the 485 problems from the forum. Recovery is measured on diagnosed threads and does not carry over to undiagnosed ones, whose first posts every reader judges sufficient less often (Section~\ref{sec:rq4}). Images and attachments were not collected, so every reader saw text only, and the mask is procedural: forum posts can be edited after replies arrive.

\section{Related Work}

\noindent Empirical studies of performance bugs characterize root causes and fixes from developer reports, first for server and desktop software~\cite{jin2012performance,nistor2013discovering,zaman2012qualitative} and later for JavaScript~\cite{selakovic2016performance}, deep-learning systems~\cite{cao2022dlperf}, and HPC codes~\cite{azad2023hpcbugs}. For FPGA development, mining studies classify defects in the synthesis tools~\cite{herklotz2020fpga,zhang2025fpgasynth,wang2025bambu} and study developers' questions about hardware description languages~\cite{yousefifeshki2023hdl}. Performance engineering codifies recurring problems and their remedies as antipatterns~\cite{smith2000antipatterns}. Our codebook applies the root-cause template of these studies to performance problems in developers' HLS designs.

LLMs have been evaluated on diagnosis from reports in other domains. Roy et al.~\cite{roy2024rca} give LLM agents the title and description of cloud incidents and judge the predicted root causes by hand, and benchmarks for microservice failures supply telemetry instead~\cite{cai2026microservice}. Xiao et al.~\cite{xiao2025faultloc} show that fault localization succeeds far more often with the bug report than without it, and Kabir et al.~\cite{kabir2024stackoverflow} rate ChatGPT answers to Stack Overflow programming questions. None of these studies scores the diagnosis of performance problems against a thread's settled cause.

LLM work on HLS focuses on generation and optimization. HLS-Eval benchmarks code generation and editing on 94 designs~\cite{abikaram2025hlseval}, ChatHLS debugs HLS errors and tunes directives~\cite{li2026chathls}, and HLSPilot~\cite{xiong2024hlspilot}, agent factories~\cite{bhandwaldar2026agents}, and HLSmith~\cite{luo2026hlsmith} translate and restructure kernels for speed, extending directive search~\cite{sohrabizadeh2022autodse,yao2025directives}. HLSClaw~\cite{ge2026hlsclaw} comes closest to diagnosis: its agent profiles a design, diagnoses the bottleneck with a knowledge graph built from vendor documentation, and rewrites the code, and it is scored by the latency speedup on 12 benchmark designs. In these systems, diagnosis is an internal step scored through the final result. We score the diagnosis itself, on problems that developers reported, and compare it with human readers.

\section{Conclusion}

\noindent For most diagnosed problems in this sample, Claude Opus 5.5 with the codebook names the settled cause from the first post alone, more often than every baseline evaluated out of sample. The data do not show an advantage over human readers and are too small to show equivalence. High confidence marks the answers most likely to be right, and recovery falls when the cause lies with the tool. For the undiagnosed half, every reader judges most first posts at least partly sufficient for a likely cause. Next steps are a held-out evaluation with other model families, a synthesis check of the causes named for undiagnosed posts, and a deployment as a first responder on new posts.

\section*{Data Availability}

\noindent The replication artifact is available at \artifactlink. It holds the thread identifiers and URLs, both label versions and codebooks, the model outputs and human responses, the baseline code and predictions, and the supplementary run's instructions, prompt, and raw outputs, with scripts that recompute every reported statistic from these files. Post texts are not redistributed: the artifact links each thread and records the SHA-256 of every first post given to a model, so the model runs and the text baselines cannot be rerun from the artifact alone.

\section*{Acknowledgment}

\noindent This work was supported in part by the U.S. National Science Foundation under Award No. 2544013. Any opinions, findings, and conclusions or recommendations expressed in this material are those of the authors and do not necessarily reflect the views of the National Science Foundation.

\bibliographystyle{IEEEtran}
\IEEEtriggeratref{44}
\bibliography{refs}

\end{document}